\documentclass[preprintnumbers]{revtex4}
\usepackage{amssymb}
\usepackage{amsmath}
\usepackage{graphicx}
\usepackage{calligra}
\usepackage{mathrsfs}
\usepackage{dcolumn}
\usepackage{bm}
\usepackage{subfigure}
\usepackage{color}
\usepackage{CJKutf8}
\usepackage{float}
\numberwithin{equation}{section}
\numberwithin{figure}{section}

\usepackage{subfig}

\begin{document}
\title{Thermodynamic Topology, Photon Spheres and Shadows of Schwarzschild Black Holes from a Generalized Uncertainty Principle}
\author{Shan-Xia Bao$^{1,2}$,Huai-Fan Li$^{3,4}$, Yun-Zhi Du$^{1,2,3}$}
\thanks{\emph{e-mail:duyzh22@sxdtdx.edu.cn }(corresponding author)}

\address{$^1$Department of Physics, Shanxi Datong University, Datong 037009, China\\
$^2$Institute of Theoretical Physics, Shanxi Datong University, Datong, 037009, China\\
$^3$State Key Laboratory of Quantum Optics and Quantum Optics Devices, Shanxi University, Taiyuan 030006, China\\
$^4$College of General Education, Shanxi College of Technology, Shuozhou 036000, China\\}

\begin{abstract}

In recent years, significant progress has been made in the topological study of black hole thermodynamics and photon sphere structures. By introducing a topological number, different black hole systems can be classified into several universal classes. This generic classification is particularly pronounced in the thermodynamic limit, offering valuable insights for constructing a comprehensive framework of quantum gravity. In this paper, based on the spacetime metric deformation induced by the generalized uncertainty principle (GUP), we investigate the thermodynamic topology, photon sphere and shadow of a deformed Schwarzschild black hole, and employ Duan's topological current method to explore the influence of the GUP correction parameter on the topology of the photon sphere. Our results show that, compared with the standard Schwarzschild black hole, the event horizon location and ADM mass of the deformed black hole remain unchanged, whereas both the photon sphere radius and the black hole shadow size decrease monotonically with the increase of the GUP correction parameter, exhibiting a distinct quantum-gravitational optical shift. Further analysis reveals that within this GUP-corrected framework, the total topological charges of both the deformed Schwarzschild black hole and its photon sphere remain $W=-1$, with no topological phase transition occurring. This indicates that the topological properties in both the thermodynamic phase space and the optical structure of black holes exhibit remarkable stability against quantum gravity corrections. Finally, by comparing with the Event Horizon Telescope (EHT) observational data of the Galactic Center black hole Sgr A*, this study establishes new observational constraints bounds for the GUP parameter. This work provides a theoretical foundation and an observational pathway for testing quantum gravity effects in strong gravitational field regimes.

\end{abstract}

\maketitle

\section{Introduction}\label{one}

In recent years, topology has emerged as a powerful tool for probing the intrinsic properties of black holes. By employing the Brouwer degree of continuous maps, a recent study  \cite{1} demonstrated that, in axisymmetric and stationary configurations, light rings-key signatures of ultracompact objects formed by classical gravitational collapse under zero-energy conditions-always appear in pairs, comprising one stable and one unstable branch. This conclusion holds independently of the specific spacetime dynamics, thereby revealing a fundamental feature of the gravitational structure. Subsequently, this analysis was extended to black hole backgrounds, leading to a key theorem \cite{2}: in a (3+1)-dimensional asymptotically flat black hole spacetime with a non-extremal, topologically spherical Killing horizon, at least one standard unstable light ring exists outside the horizon for each rotational direction. This insight provides a broad perspective on the origin of black hole shadows: in non-rotating spacetimes, the shadow originates from an unstable photon sphere, whereas in rotating ones, it arises from unstable light rings.

Furthermore, topological methods have been successfully applied to the study of causal and optical structures of black holes \cite{3,4}. In particular, unstable circular photon orbits near black holes-namely, photon spheres-exhibit nontrivial topological features: each photon sphere is associated with a topological charge, characterized by an integer winding number in the impact-parameter space of null geodesics. These winding numbers encode the qualitative behavior of light rays propagating near the black hole and thus provide a topological classification of photon orbits. Notably, the sum of all winding numbers remains invariant under smooth deformations of the spacetime geometry, and, under the weak cosmic censorship conjecture, the total external topological charge is fixed to $-1$ \cite{5,6,7,8,9}. This conservation law reflects the stability of causal boundaries and establishes topological invariants as powerful consistency checks for black hole spacetimes.

Recent years have witnessed a surge of studies on photon spheres and shadows for various black hole solutions \cite{10,11,12,13,14,15,16,17,18,19,20,21,22}. In particular, photon spheres and shadows in spacetimes modified by the generalized uncertainty principle (GUP)-a common phenomenological implementation of quantum gravity effects-have attracted considerable attention \cite{23,24,25,26,27}. As a prevalent effective framework inspired by string theory, loop quantum gravity, and other quantum-gravity approaches \cite{28}, the GUP introduces a minimal position uncertainty and a maximal momentum by modifying the Heisenberg algebra \cite{29,30,31,32}. Within this context, black holes provide a natural arena for probing such Planck-scale effects, and numerous works have explored GUP corrections to Hawking radiation, remnants, and black hole thermodynamics \cite{33,34,35,36,37,38,39,40,41,42,43,44,45,46,47,48,49,50}. Consequently, the Hawking temperature and entropy acquire deformation-dependent modifications governed by the GUP. These corrections are not merely formal; they can potentially alter phase transitions, horizon stability, and observable quantities such as shadow radii \cite{3,51,52}.

Nevertheless, a systematic investigation of how GUP corrections affect the topological structure of photon spheres and the corresponding shadow observables remains lacking. Recently, Ref.\cite{41} constructed an extended metric function within the GUP framework, which preserves the ADM mass and horizon radius of the Schwarzschild black hole while reproducing the GUP-corrected temperature via surface gravity. This construction provides a concrete model platform for addressing the above issues. Motivated by this model, we pose two questions: under such GUP modifications, are the topological charges of the deformed Schwarzschild black hole and its photon spheres still conserved? Does the GUP induce a topological phase transition of photon spheres?

This paper aims to establish a systematic framework for the topological structure of photon spheres and shadow observations in GUP-modified black holes. The paper is organized as follows. In Sec. 2, we briefly review the construction of the GUP-modified black hole metric. In Sec. 3, we analyze the topology of the Davies phase transition under GUP corrections. In Sec. 4, based on the GUP-derived metric, we discuss the topological structure of photon spheres, the photon-sphere radius, and the shadow radius. We compute the topological charges and their dependence on the GUP deformation parameter, analyze the quantum-gravitational shifts of the photon-sphere and shadow radii, and compare our theoretical results with observational data for the Galactic center black hole Sgr A*, thereby placing constraints on the deformation parameters. Finally, Sec. 5 presents our conclusions and discussion.

\section{GUP-Modified Extension and Thermodynamic Quantities} \label{two}

For a static, spherically symmetric spacetime, we adopt the metric ansatz \cite{41}:
\begin{eqnarray}
d{{s}^{2}}=-f(r)d{{t}^{2}}+{{f}^{-1}}(r)d{{r}^{2}}+{{r}^{2}}d{{\Omega }^{2}},\label{2.1}
\end{eqnarray}
the metric function taking the GUP-corrected form:
\begin{eqnarray}
f(r)=\left( 1-\frac{2GM}{r} \right)[1+H(r)],\label{2.2}
\end{eqnarray}
where $H(r)$ encodes the GUP corrections. We impose two conditions: (i) the ADM mass remains $M$, and (ii) the horizon radius is fixed at ${{r}_{h}}=2GM$. The surface gravity is $\kappa ={{\left. \frac{df(r)}{2dr} \right|}_{r={{r}_{h}}}}$, and the Hawking temperature is $T=\frac{\kappa }{2\pi }$. A straightforward calculation yields:
\begin{eqnarray}
{{\left. \frac{df(r)}{dr} \right|}_{r={{r}_{h}}}}=\frac{1+H({{r}_{h}})}{2GM},\label{2.3}
\end{eqnarray}
from which the GUP-corrected Hawking temperature takes the form \cite{41}:
\begin{eqnarray}
{{T}_{GUP}}=\frac{m_{p}^{2}}{8\pi M}\frac{1}{1-2\beta {{M}^{2}}/m_{p}^{2}}\label{2.4}
\end{eqnarray}
and the corresponding GUP-corrected entropy is:
\begin{eqnarray}
{{S}_{GUP}}=\frac{4\pi {{M}^{2}}}{m_{p}^{2}}-\frac{4\pi \beta {{M}^{4}}}{m_{p}^{4}},\label{2.5}
\end{eqnarray}
where $\beta $ is the GUP deformation parameter, and we work in natural units with the Planck mass $m_{p}^{2}=1/G$ ($\hbar =c={{k}_{B}}=1$).
For ${{M}^{2}}<<m_{p}^{2}/(2\beta )$, one recovers the standard Hawking temperature ${{T}_{H}}=m_{P}^{2}/(8\pi M)$; at larger masses, the GUP correction factor enhances the temperature relative to the semiclassical result.

As shown in Fig. 2.1, for a representative GUP deformation parameter $\beta $, we compare the GUP-corrected temperature ${{T}_{GUP}}$ and the standard Hawking temperature ${{T}_{H}}$ as functions of the GUP entropy ${{S}_{GUP}}$. In contrast to ${{T}_{H}}$, which decreases monotonically with increasing ${{S}_{GUP}}$, the GUP-corrected temperature exhibits a non-monotonic behavior: it drops rapidly from a high value at small entropy, reaches a minimum plateau over an intermediate entropy range, and then rises again at larger entropy. This distinctive shape reflects the regularizing effect of the generalized uncertainty principle in the deep quantum gravity regime, including the presence of a black hole remnant and significant GUP corrections at both low and high entropy scales.
\begin{figure}[htb]
\centering
\includegraphics[width=8cm,height=4.5cm]{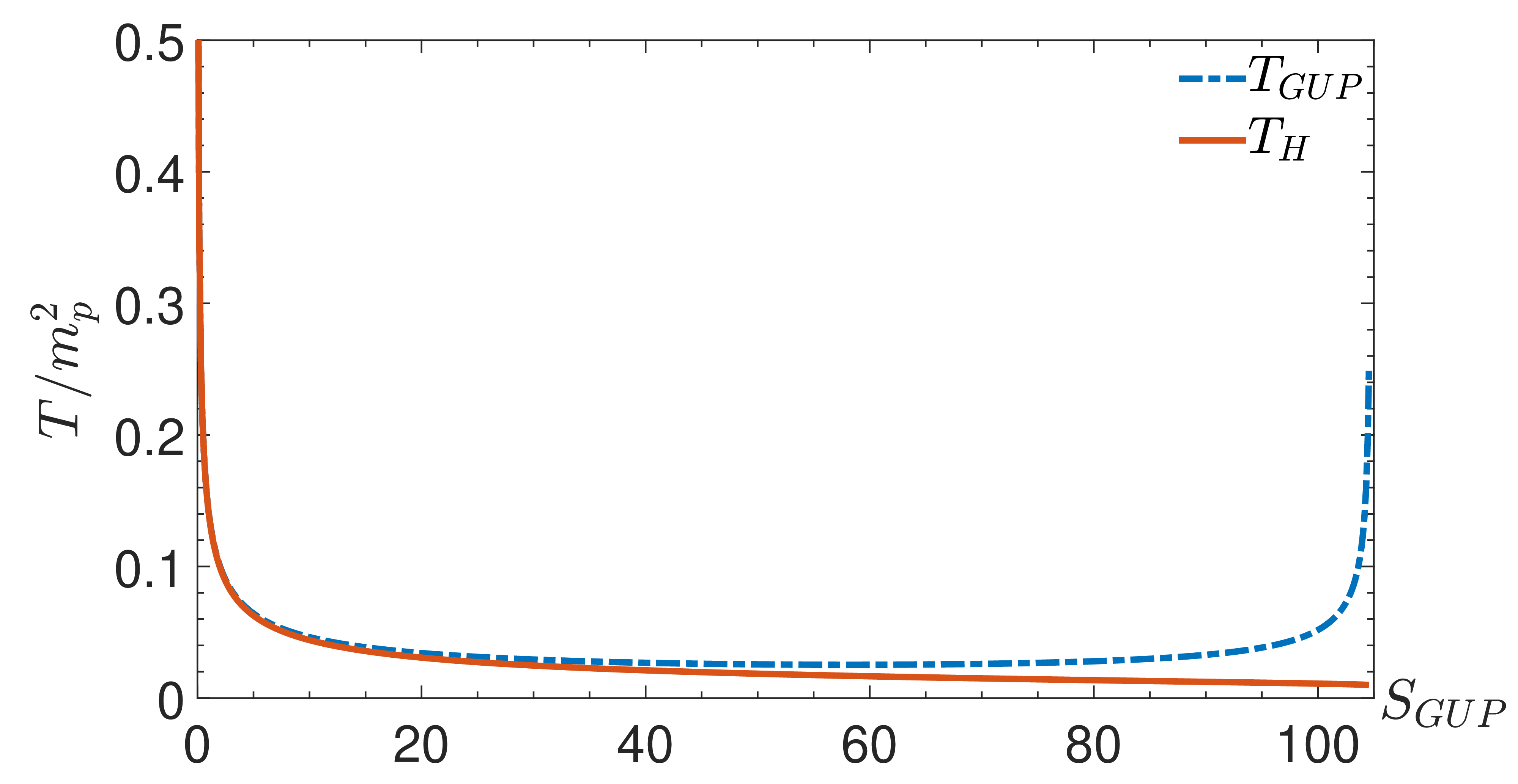}
\caption{(Color online) ${{T}_{GUP}}/m_{p}^{2}$ (dashed) and ${{T}_{H}}/m_{p}^{2}$ (solid) versus ${{S}_{GUP}}$ for a representative $\beta =0.03$.}
\end{figure}

Comparing Eqs. (2.3) and (2.4) yields:
\begin{eqnarray}
H({{r}_{h}})=\frac{2\beta {{M}^{2}}/m_{p}^{2}}{1-2\beta {{M}^{2}}/m_{p}^{2}}.\label{2.6}
\end{eqnarray}
Requiring $H(r)(r\to \infty )\to 0$ faster than $1/r$ to preserve the ADM mass leads to the minimal profile, and the GUP-deformed lapse function can be obtained as \cite{41}:
\begin{eqnarray}
f(r)=\left( 1-\frac{2GM}{r} \right)\left( 1+\frac{2\beta {{M}^{2}}/m_{p}^{2}}{1-2\beta {{M}^{2}}/m_{p}^{2}}{{\left( \frac{2GM}{r} \right)}^{2}} \right)=\left( 1-\frac{2GM}{r} \right)\left( 1+A{{\left( \frac{2GM}{r} \right)}^{2}} \right).\label{2.7}
\end{eqnarray}
We introduce the dimensionless parameter $A$ defined as $A=\frac{2\beta {{M}^{2}}/m_{p}^{2}}{1-2\beta {{M}^{2}}/m_{p}^{2}}$, serves as an equivalent effective parameter characterizing the strength of GUP corrections. As $r\to \infty $, the geometry is asymptotically flat, while near the horizon the redshift structure is significantly modified so that the geometric temperature matches the GUP result.

We now compute the components of the Einstein tensor $G_{\nu }^{\mu }$ for the metric (2.7). We find \cite{53}:
\begin{eqnarray}
G_{t}^{t}=G_{r}^{r}=\frac{1}{r}\frac{df}{dr}+\frac{f-1}{{{r}^{2}}}=-\frac{A}{{{r}^{2}}}\left( 1-\frac{3GM}{r} \right){{\left( \frac{2GM}{r} \right)}^{2}}.\label{2.8}
\end{eqnarray}
\begin{eqnarray}
G_{\theta }^{\theta }=\frac{{{d}^{2}}f}{2d{{r}^{2}}}+\frac{1}{r}\frac{df}{dr}=\frac{A}{{{r}^{2}}}\left( 1-\frac{6GM}{r} \right){{\left( \frac{2GM}{r} \right)}^{2}}.\label{2.9}
\end{eqnarray}
From the Einstein field equations:
\begin{eqnarray}
G_{\nu }^{\mu }=8\pi T_{\nu }^{\mu }.\label{2.10}
\end{eqnarray}
we conclude that a non-zero effective stress-energy tensor of GUP origin emerges. In particular, we can define $T_{\nu }^{\mu }=(-\rho ,{{p}_{r}},{{p}_{t}},{{p}_{t}})$ with
\begin{eqnarray}
\rho =-G_{t}^{t}\rho =-{{p}_{r}}{{p}_{t}}=G_{\theta }^{\theta }.\label{2.11}
\end{eqnarray}
Note that the relation $\rho \ne {{p}_{r}}$ reflects a radial equation of state of vacuum or dark-energy type \cite{26,54}. However, since ${{p}_{r}}\ne {{p}_{t}}$, the effective matter sector induced by GUP is anisotropic. The deviation of the entropy function from the standard area law in Eq. (2.5) thus acts as a geometric source, generating an anisotropic stress-energy tensor without the need for any explicit matter fields. In this sense, GUP manifests itself as an effective, emergent gravitational matter content associated with the horizon microstructure. This conclusion agrees with that of Ref. \cite{26}.

Furthermore, from Eqs. (2.4) and (2.5) one obtains:
\begin{eqnarray}
d{{T}_{GUP}}&=&\left( -\frac{m_{p}^{2}}{8\pi {{M}^{2}}}\left( 1+\frac{2\beta {{M}^{2}}/m_{p}^{2}}{1-2\beta {{M}^{2}}/m_{p}^{2}} \right)+\frac{\beta }{2\pi {{(1-2\beta {{M}^{2}}/m_{p}^{2})}^{2}}} \right)dM,\notag \\
d{{S}_{GUP}}&=&\left( \frac{8\pi M}{m_{p}^{2}}-\frac{16\pi \beta {{M}^{3}}}{m_{p}^{4}} \right)dM\label{2.12}
\end{eqnarray}
from which the heat capacity of the system follows as:
\begin{eqnarray}
{{C}_{GUP}}={{T}_{GUP}}\frac{\partial {{S}_{GUP}}}{\partial {{T}_{GUP}}}=\frac{8\pi {{M}^{2}}}{m_{p}^{2}}\frac{{{(1-2\beta {{M}^{2}}/m_{p}^{2})}^{2}}}{6\beta {{M}^{2}}/m_{p}^{2}-1}.\label{2.13}
\end{eqnarray}
With the GUP correction, the minimum temperature of the system is given by:
\begin{eqnarray}
{{T}_{\min }}=\frac{3{{m}_{p}}}{16\pi }\sqrt{6\beta }.\label{2.14}
\end{eqnarray}
\begin{figure}[htbp]
\centering
\subfigure[]{\includegraphics[width=8cm,height=4.5cm]{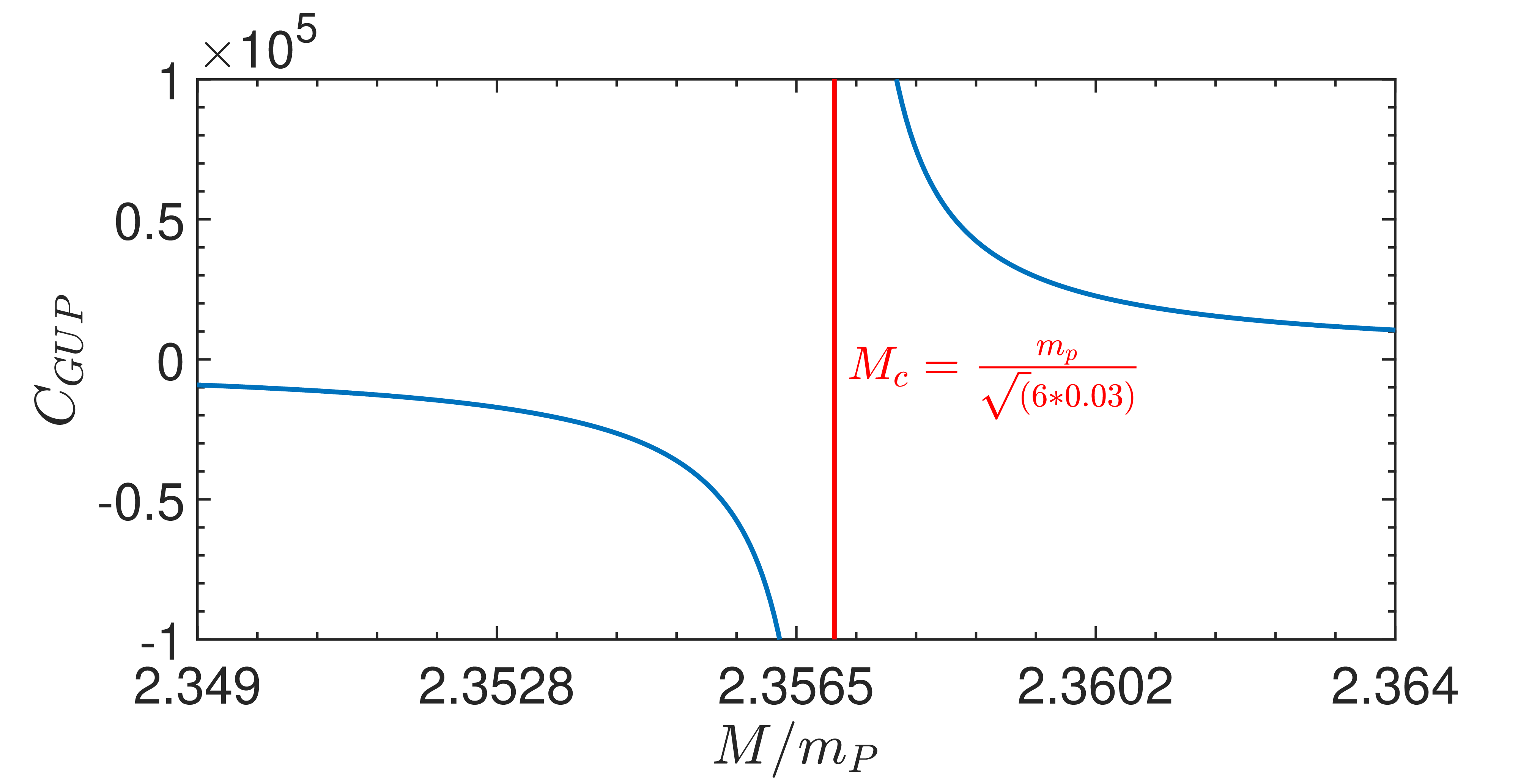}}~
\hspace{0.000001cm}
\subfigure[]{\includegraphics[width=8cm,height=4.5cm]{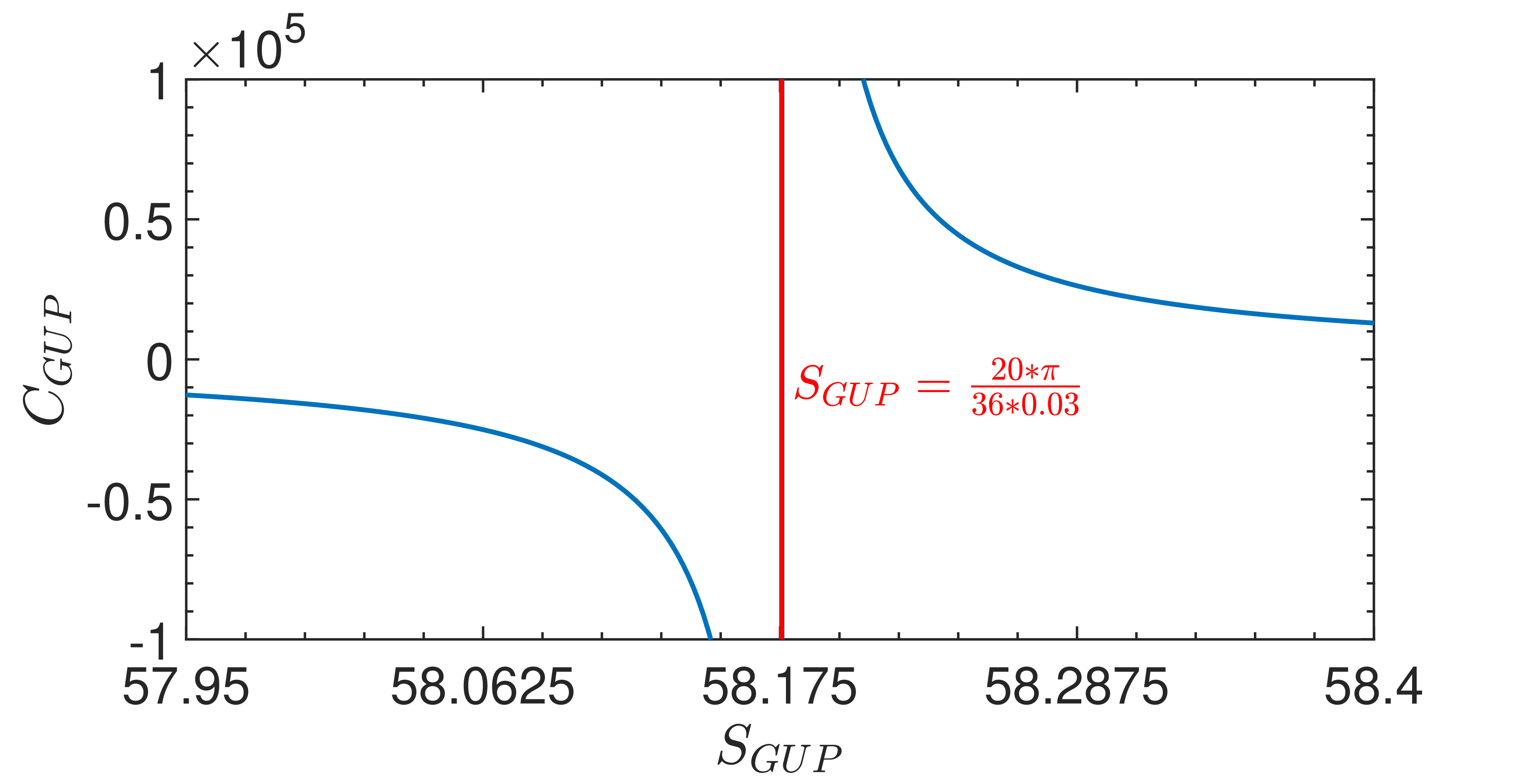}}~
\vskip -1mm \caption{(Color online) (a)${{C}_{GUP}}-M$ curve and (b) ${{C}_{GUP}}-{{S}_{GUP}}$ curve ($\beta =0.03$).}
\end{figure}

As shown in Fig. 2.2, the GUP-corrected heat capacity exhibits a novel thermodynamic structure that is absent in the standard Schwarzschild black hole. In the small-mass regime, the negative heat capacity reproduces the familiar instability of Hawking evaporation. However, at a critical mass ${{M}_{c}}={{m}_{p}}/\sqrt{6\beta }$ $\left( {{S}_{GUP}}=\frac{20\pi }{36\beta } \right)$, the heat capacity diverges and changes sign. This divergence separates two thermodynamic phases: (i) an unstable Schwarzschild-like branch ${{C}_{GUP}}<0$ and (ii) a stable massive branch ${{C}_{GUP}}>0$, in which the black hole heats up more slowly and possesses a thermodynamic self-regulation feature. This positive heat capacity phase, which does not exist in semiclassical general relativity, originates entirely from the GUP-induced effective phase-space compactification. In summary, these features indicate that the GUP not only modifies the Hawking temperature but also fundamentally reshapes the thermodynamic phase structure of black holes \cite{41}. These conclusions lay the foundation for our further discussion of the GUP-corrected spacetime topology, photon sphere and shadow properties.

\section{Topology of Davies phase transition} \label{three}

\begin{figure}[htbp]
\centering
\subfigure[]{\includegraphics[width=13cm,height=6.5cm]{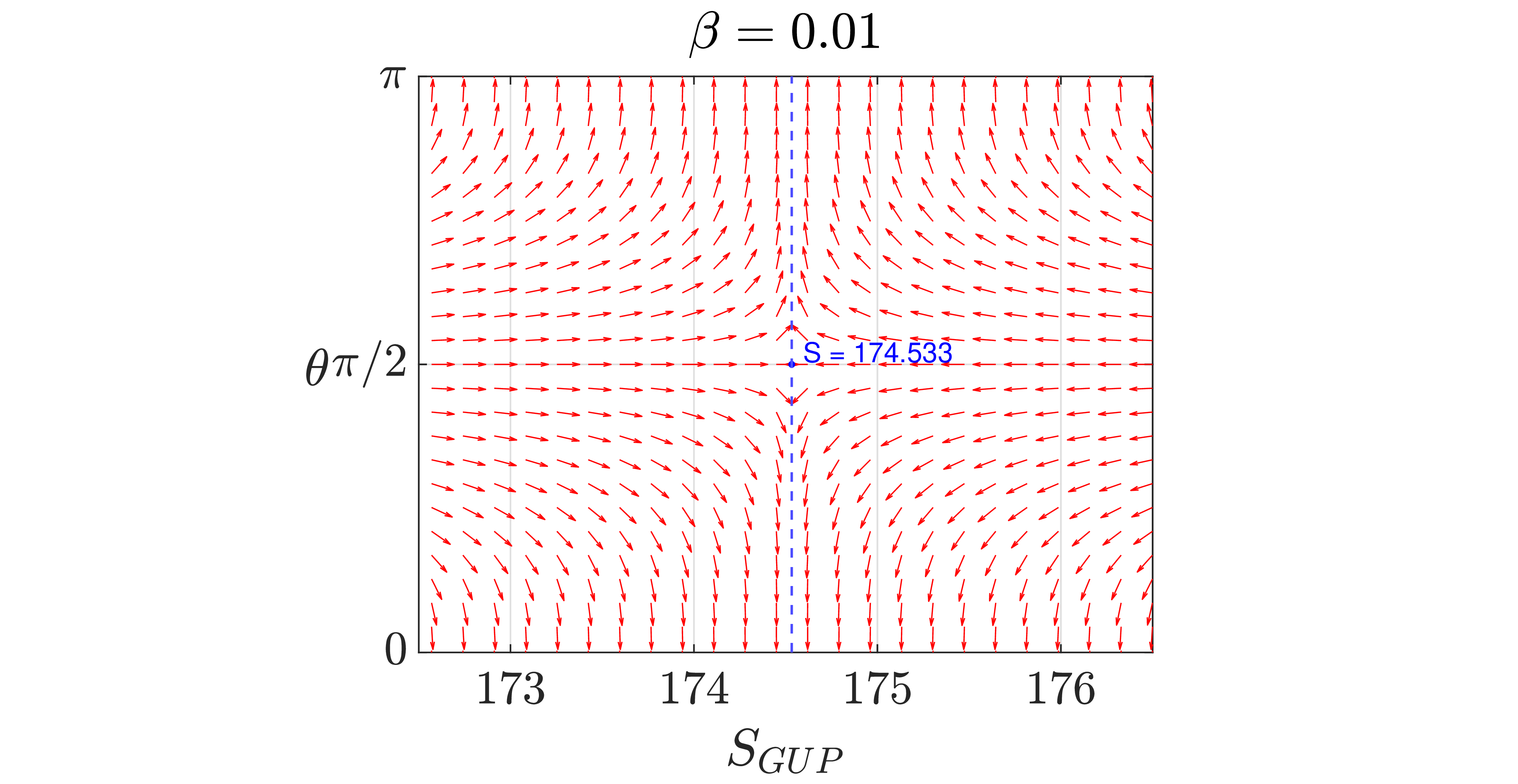}}~
\\
\subfigure[]{\includegraphics[width=13cm,height=6.5cm]{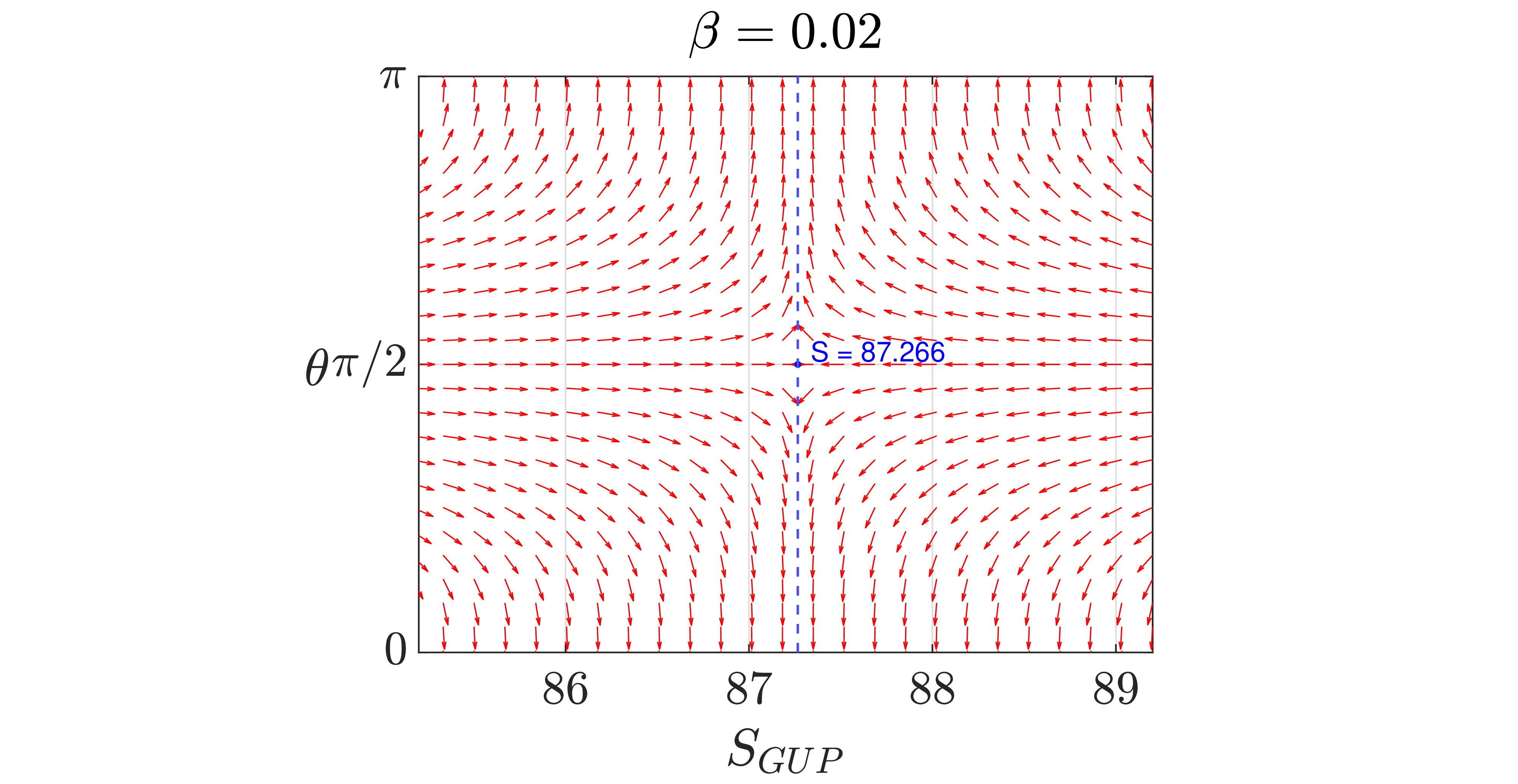}}~
\\
\subfigure[]{\includegraphics[width=13cm,height=6.5cm]{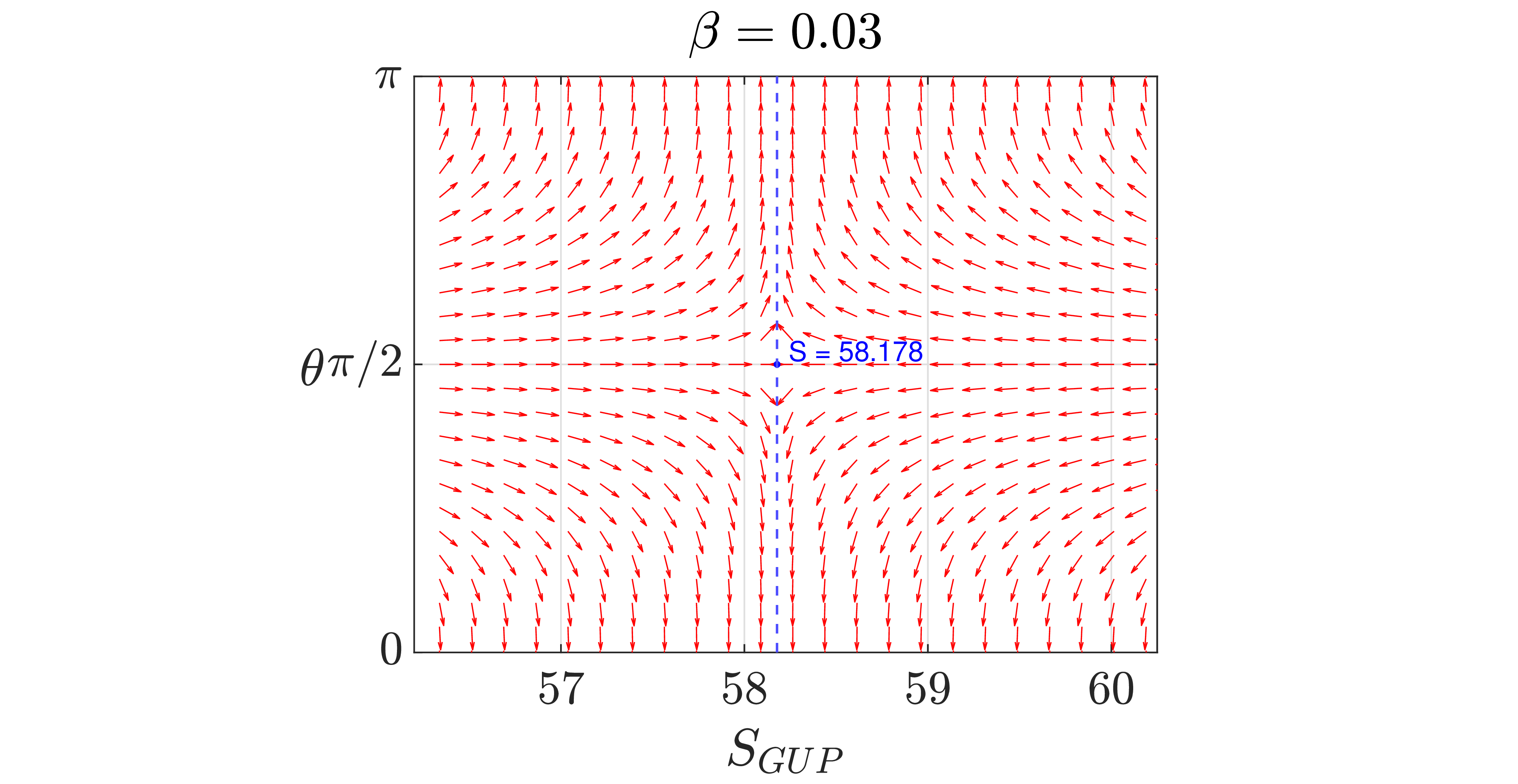}}~
\vskip -1mm \caption{(Color online)  ${{S}_{GUP}}-\theta $ Vector field diagrams for(a) $\beta =0.01$; (b) $\beta =0.02$; (c) $\beta =0.03$.}
\end{figure}

As a specific type of phase transition, Davies pointed out that a phase transition occurs at the point where the heat capacity diverges (also known as the Davies point) \cite{55}. At this point, the discontinuity in the first derivative of the free energy implies a second-order phase transition. This situation differs significantly from a critical point, where adjacent phases are locally thermodynamically stable; for the Davies-type phase transition point, one adjacent phase is stable while the other is unstable, which is consistent with the phase transition shown in Fig. 2.2. Despite this distinction, one can still assign topological features to it by means of Duan's topological current theory \cite{56,57,58,59}. Specifically, within the framework of Duan's $\phi $-mapping topological current theory \cite{60,61,62,63,64}, by appropriately choosing a thermodynamic potential, the phase transition behavior of a black hole thermodynamic system can be transformed into a classification problem of the zero points of the topological current.

In this section, the above topological analysis method is extended to the deformed Schwarzschild black hole under the generalized uncertainty principle (GUP) correction. The aim is to examine the topological properties of the black hole thermodynamic phase space in the context of this quantum gravity correction, and in particular to explore whether the GUP correction parameter substantially affects the topological charge and its classification.

Based on the above analysis, the thermodynamic potential is chosen as:
\begin{eqnarray}
\Phi &=&\frac{1}{\sin \theta }\frac{1}{{{T}_{GUP}}},\label{3.1}\\
{{\phi }^{S}}&=&\frac{\partial \Phi }{\partial {{S}_{GUP}}}=\frac{1}{\sin \theta }\frac{\partial }{\partial {{S}_{GUP}}}\left( \frac{1}{{{T}_{GUP}}} \right){{\phi }^{\theta }}=\frac{\partial \Phi }{\partial \theta }=-\frac{\csc \theta \cot \theta }{{{T}_{GUP}}}.\label{3.2}
\end{eqnarray}
From Eq. (2.5), one has:
\begin{eqnarray}
\frac{{{M}^{2}}}{m_{p}^{2}}=\frac{1\pm \sqrt{1-\beta {{S}_{GUP}}/\pi }}{2\beta }=\frac{1-\sqrt{1-\beta {{S}_{GUP}}/\pi }}{2\beta }.\label{3.3}
\end{eqnarray}
Substituting Eq. (3.3) into Eq. (2.4) and using Eq. (3.2), the corresponding vector field diagrams can be plotted as FIG.3.1. As shown in the fig 3.1, we plot the ${{S}_{GUP}}-\theta $ vector diagrams for different values of the GUP deformation parameter $\beta $.  Following the method developed in Refs. \cite{56,59} for analyzing the behavior of the unit vector of $\phi $, we compute the winding number at the Davies point for each case.

Under the GUP correction, although the critical position shifts toward larger entropy as $\beta $ decreases, the winding number at the Davies point remains $W=-1$ for all values of $\beta $. That is, under the GUP correction, the topological charge (i.e., the winding number) at the Davies phase transition point remains exactly the same as in the standard Schwarzschild black hole case, always staying at $W=-1$, and is not altered by the introduction of the GUP correction. It can thus be inferred that, at least within the current GUP correction framework considered, the topological invariant of the black hole thermodynamic phase space exhibits robustness against quantum gravity corrections-the GUP does not induce a topological phase transition at the thermodynamic level. This conclusion corroborates the subsequent analysis of the total topological charge of the photon sphere, both pointing to the universal feature that the topological structure remains unchanged under GUP corrections. Furthermore, the potential function is taken as:
\begin{eqnarray}
V(S)=\frac{1}{{{T}_{GUP}}}.\label{3.4}
\end{eqnarray}
Near the critical point, three distinct $V({{S}})-{{S}_{GUP}}$ curves can be obtained.

\begin{figure}[htb]
\centering
\includegraphics[width=8cm,height=4.5cm]{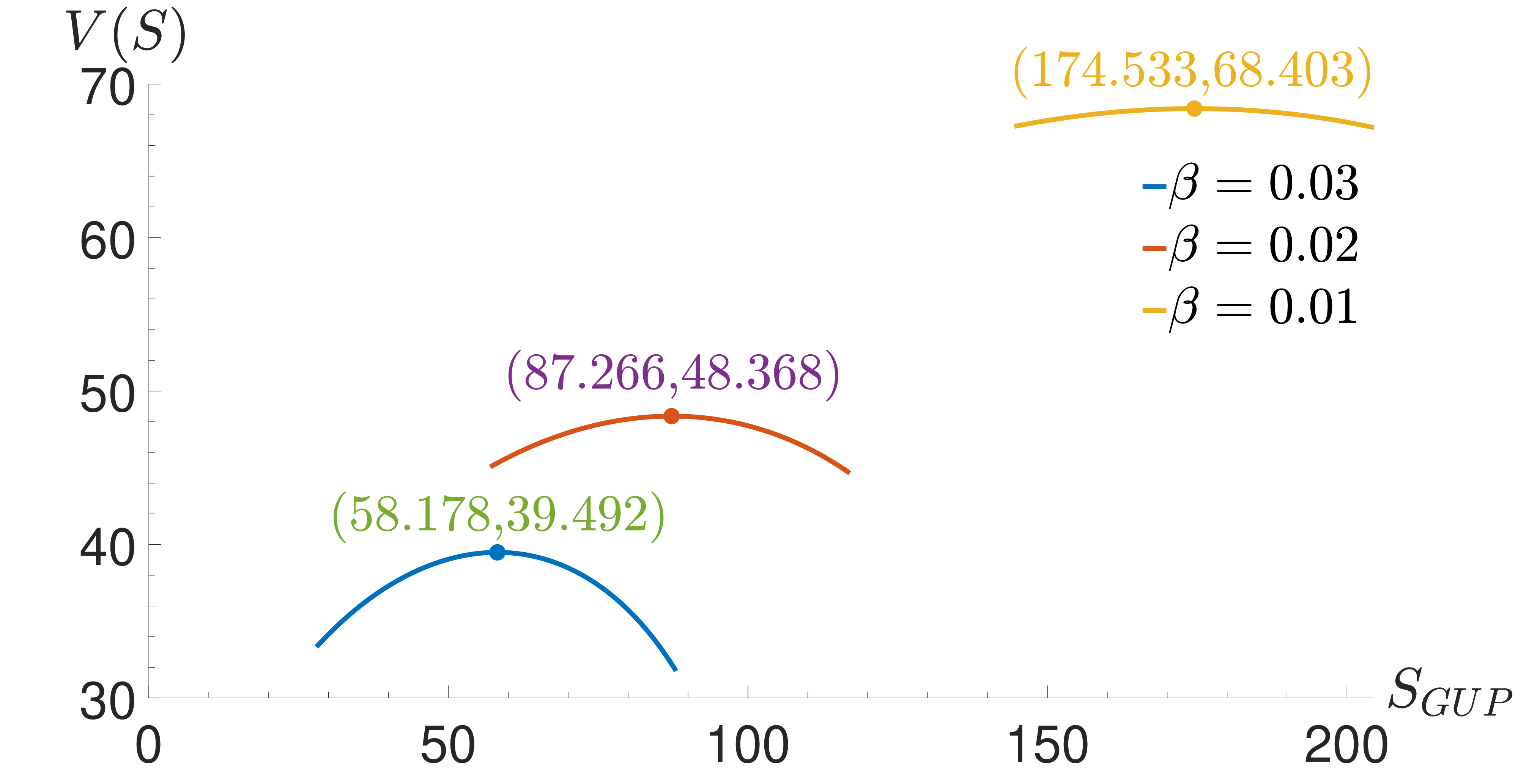}
\caption{(Color online) $V({{S}})-{{S}_{GUP}}$ curves near the critical point for $\beta =0.01,0.02,0.03$ respectively.}
\end{figure}

The $V({{S}})-{{S}_{GUP}}$ curves in Fig. 3.2 clearly mark the critical positions corresponding to the Davies phase transition points for three different GUP deformation parameters $\beta $, which are consistent with the ${{S}_{GUP}}-\theta $ vector field diagram  results in Fig. 3.1, and the winding number is $W=-1$ for all $\beta $ values. This further indicates that the GUP correction only changes the position of the critical point while keeping the topological classification of the system unchanged.

\section{Photon Spheres} \label{fore}

A photon sphere is a region consisting of null geodesics that forms the boundary for any stable photon orbits within the strong gravitational field of a black hole. It represents the location where light undergoes extreme bending due to the intense curvature of spacetime. Photon spheres can manifest in two distinct forms: stable and unstable. In the unstable case, small perturbations can cause photons to either escape to infinity or fall into the black hole. This unstable photon sphere plays a fundamental role in the study of black hole shadows, as it delineates the critical boundary between light that escapes and light that is captured by the black hole. On the other hand, a stable photon sphere resists perturbations, allowing photons to remain confined to this orbit. This feature makes it particularly relevant for investigating spacetime instabilities.

The motion of massless photons along their geodesics is governed by the Lagrangian density \cite{10,65,66,67,68,69}:
\begin{eqnarray}
H=\frac{1}{2}{{g}^{\mu \nu }}{{p}_{\mu }}{{p}_{\nu }}=0,\label{4.1}
\end{eqnarray}
where ${{p}_{\mu }}=\frac{d{{x}_{\mu }}}{d\lambda }$ denotes the generalized and momenta, $\lambda $ is the affine parameter. Since the spherically symmetric of this system, we focus on equatorial geodesics with $\theta =\pi /2$. Thus the Lagrangian becomes:
\begin{eqnarray}
-f(r){{\left( \frac{dt}{d\tau } \right)}^{2}}+{{f}^{-1}}f(r){{\left( \frac{dr}{d\tau } \right)}^{2}}+{{r}^{2}}{{\left( \frac{d\varphi }{d\tau } \right)}^{2}}=0,\label{4.2}
\end{eqnarray}
where $\tau $ is the proper time. Furthermore, there are two conserved quantities of the static and spherically symmetric spacetime:
\begin{eqnarray}
E=-\frac{\partial H}{\partial \dot{t}}=f(r)\dot{t},~\bar{L}=-\frac{\partial H}{\partial \dot{\varphi }}={{r}^{2}}\dot{\varphi }.\label{4.3}
\end{eqnarray}
Using the null condition $d{{s}^{2}}=0$, one can rewrite the radial component of the geodesic equations as:
\begin{eqnarray}
\frac{1}{{{b}^{2}}}={{\left( \frac{dr}{d\lambda } \right)}^{2}}+\frac{f(r)}{r},\label{4.4}
\end{eqnarray}
where we rescale the affine parameter $\lambda $ as $\lambda /\left| L \right|$, $b=\left| L \right|/E$ is the impact parameter, $L$ and $E$ are the conserved angular momentum and energy of photons, respectively. From Eq. (4.2), the effective potential governing light rays is defined as:
\begin{eqnarray}
{{V}_{eff}}(r)=\frac{\sqrt{f(r)}}{r}.\label{4.5}
\end{eqnarray}

Unstable circular null geodesics at radius ${{r}_{ph}}$, which constitute a photon sphere of radius ${{r}_{ph}}$, are determined by:
\begin{eqnarray}
{{V}_{eff}}({{r}_{ph}})=\frac{1}{{{b}_{ph}}},V{{'}_{eff}}({{r}_{ph}})=0,V'{{'}_{eff}}({{r}_{ph}})<0,\label{4.6}
\end{eqnarray}
where ${{b}_{ph}}$ is the corresponding shadow radius. With the fixed impact parameter we can visualize the radial motion by a motion in the classical potential. Here the unstable photon radius is marked by ${{r}_{ph}}$, which is determined by the implicit express:
\begin{eqnarray}
{{r}_{ph}}{f}'({{r}_{ph}})-2f({{r}_{ph}})=0.\label{4.7}
\end{eqnarray}
Taking the photon sphere radius ${{r}_{ph}}=3GM\eta $, with $\eta $ a dimensionless parameter and substituting Eq. (2.7) into Eq. (4.7) yields:
\begin{eqnarray}
27{{\eta }^{3}}-27{{\eta }^{2}}+24\eta A-20A=0,\label{4.8}
\end{eqnarray}
while the corresponding shadow radius ${{b}_{ph}}$ can be expressed as:
\begin{eqnarray}
{{b}_{ph}}&=&\frac{{\bar{L}}}{{{E}_{c}}}={{\left. \frac{r}{\sqrt{f(r,A)}} \right|}_{{{r}_{ph}}}}=\frac{r}{\sqrt{\left( 1-\frac{2M}{r} \right)\left( 1+A{{\left( \frac{2M}{r} \right)}^{2}} \right)}}=\frac{9M{{\eta }^{2}}\sqrt{3\eta }}{\sqrt{\left( 3\eta -2 \right)\left( 9{{\eta }^{2}}+4A \right)}},\notag \\
\frac{{{b}_{ph}}}{3M}&=&\frac{3{{\eta }^{2}}\sqrt{3\eta }}{\sqrt{\left( 3\eta -2 \right)\left( 9{{\eta }^{2}}+4A \right)}}.\label{4.9}
\end{eqnarray}

\begin{figure}[htb]
\centering
\includegraphics[width=8cm,height=4.5cm]{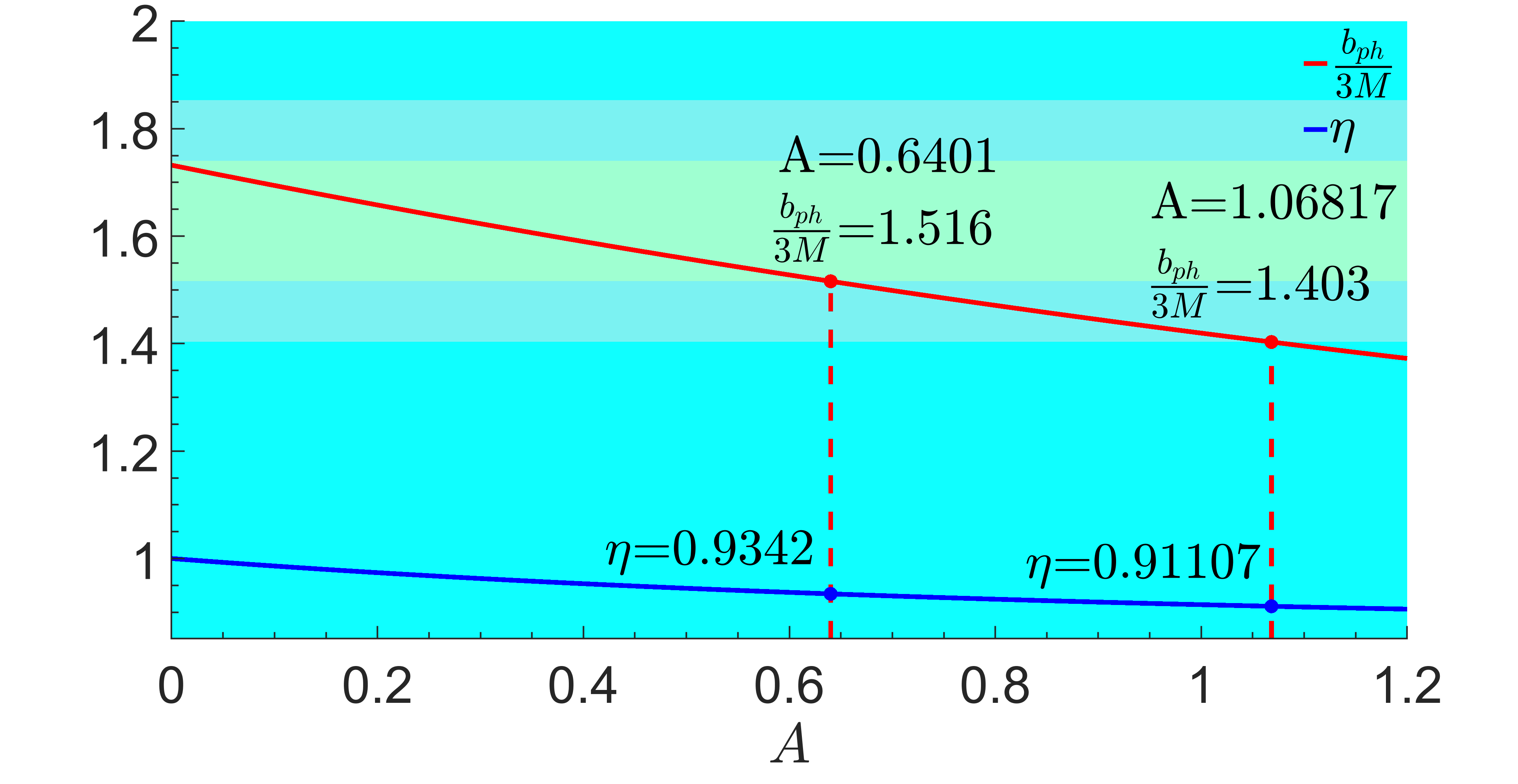}
\caption{(Color online) Curves of ${{r}_{ph}}/3GM$ ($\eta $) and ${{b}_{ph}}/3M$ as functions of GUP correction parameter $A$.}
\end{figure}
Using Eqs.(4.8) and (4.9), we plot the variations of the photon sphere radius ${{r}_{ph}}/3GM$ ($\eta $) and the corresponding shadow radius ${{b}_{ph}}/3M$ as functions of GUP correction parameter $A$. as shown in FIG. 4.1. As illustrated in Fig. 4.1, when the GUP is taken into account, the photon sphere radius ${{r}_{ph}}/3GM$ ($\eta $) and the corresponding shadow radius ${{b}_{ph}}/3M$ decreases as $A$ increases. Constrained by the latest Event Horizon Telescope (EHT) observations of Sagittarius A* \cite{70,71,72}:
\begin{eqnarray}
4.55\le {{b}_{p\text{h}}}\le 5.22,\frac{4.55}{3}={{b}_{ph}}\approx 1.516,{{b}_{ph}}=\frac{5.22}{3}\approx 1.74,\text{within }1\sigma ,\notag \\
4.21\le {{b}_{ph}}\le 5.56,\frac{4.21}{3}={{b}_{ph}}\approx 1.403,{{b}_{ph}}=\frac{5.56}{3}\approx 1.85,\text{within 2}\sigma .\label{4.10}
\end{eqnarray}
From Fig. 4.1, the allowed range of the correction parameter $A$ can be inferred as $0\le A\le 0.6401$ $(1\sigma )$ and $0\le A\le 1.06817$ $(2\sigma )$. Hence $A=\frac{2\beta {{M}^{2}}/m_{p}^{2}}{1-2\beta {{M}^{2}}/m_{p}^{2}}$, once the range of $A$ is determined, the GUP correction parameter $\beta =\frac{Am_{c}^{2}}{2(1+A){{M}^{2}}}$ is observationally constrained. Rewriting Eq. (4.5) gives:
\begin{eqnarray}
{{V}_{eff}}(r)=\frac{1}{3MG\eta }\sqrt{\left( 1-\frac{2}{3\eta } \right)\left( 1+A{{\left( \frac{2}{3\eta } \right)}^{2}} \right)}.\label{4.11}
\end{eqnarray}

\begin{figure}[htb]
\centering
\includegraphics[width=8cm,height=4.5cm]{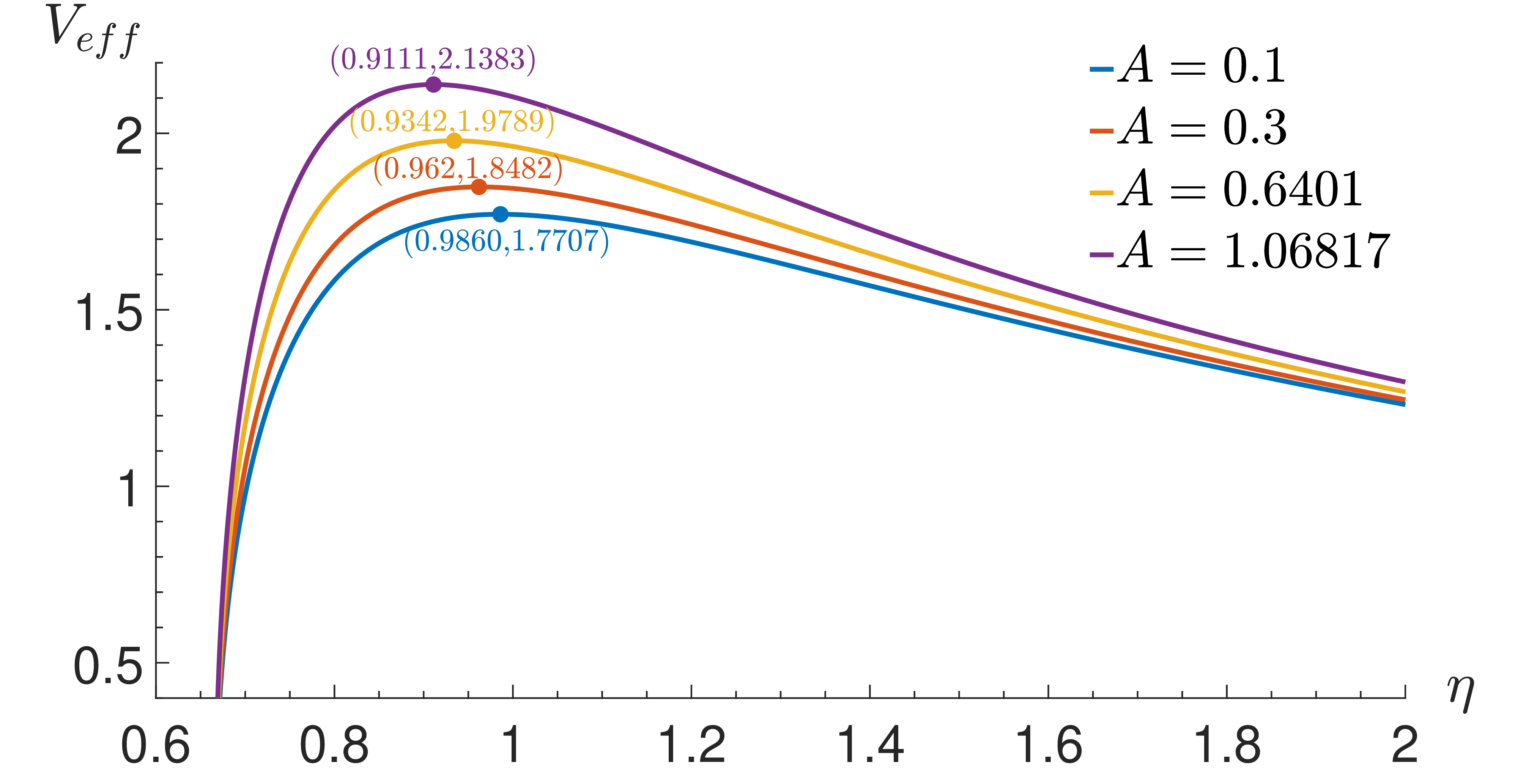}
\caption{(Color online) ${{V}_{eff}}(\eta )-\eta $ curves for different for different GUP correction parameter $A$.}
\end{figure}

As shown in Fig. 4.2, with increasing correction parameter $A$, the peak of the effective potential ${{V}_{eff}}(\eta )$ rises, while the photon sphere radius decreases. The photon spheres correspond to the critical points of the effective potential. The associated topological charge can be computed through an integral involving a Dirac delta function, which localizes the contribution precisely at the zeros of the vector field. Thanks to the spherical symmetry, the analysis reduces to studying the radial component, whose zeros directly identify the locations of photon spheres, each characterized by a well-defined topological charge $w$ \cite{3}. To investigate the topology of the photon sphere, we introduce a potential function that is regular throughout the spacetime, i.e. \cite{1,3},
\begin{eqnarray}
H(r,\theta )=\frac{1}{\sin \theta }\sqrt{\frac{f(r)}{h(r)}}=\frac{1}{\sin \theta }\frac{\sqrt{f(r)}}{r}.\label{4.12}
\end{eqnarray}
Clearly, the condition ${{\partial }_{r}}H=0$ identifies the photon sphere radius. Following the approach outlined in Ref. \cite{2}, we define a vector field $\varphi =({{\varphi }^{r}},{{\varphi }^{\theta }})$ in the form:
\begin{eqnarray}
{{\phi }^{r}}&=&\sqrt{f(r)}{{\partial }_{r}}H=\csc \theta \sqrt{f(r)}{{\partial }_{r}}\left( \frac{\sqrt{f(r)}}{r} \right)\notag \\
&=&\csc \theta \left( \frac{1}{2r}{{\partial }_{r}}f(r)-\frac{f(r)}{{{r}^{2}}} \right)=\frac{\csc \theta }{{{r}^{2}}}\left[ \frac{GM}{r}-\left( 1-\frac{3GM}{r} \right)\left( 1+2A{{\left( \frac{2GM}{r} \right)}^{2}} \right) \right],\notag \\
{{\phi }^{\theta }}&=&\frac{{{\partial }_{\theta }}H}{\sqrt{h(r)}}=\frac{{{\partial }_{\theta }}H}{r}=\frac{\cot \theta \csc \theta }{{{r}^{2}}}\sqrt{\left( 1-\frac{2GM}{r} \right)\left( 1+A{{\left( \frac{2GM}{r} \right)}^{2}} \right)}.\label{4.13}
\end{eqnarray}

\begin{figure}[htbp]
\centering
\subfigure[]{\includegraphics[width=9.5cm,height=5cm]{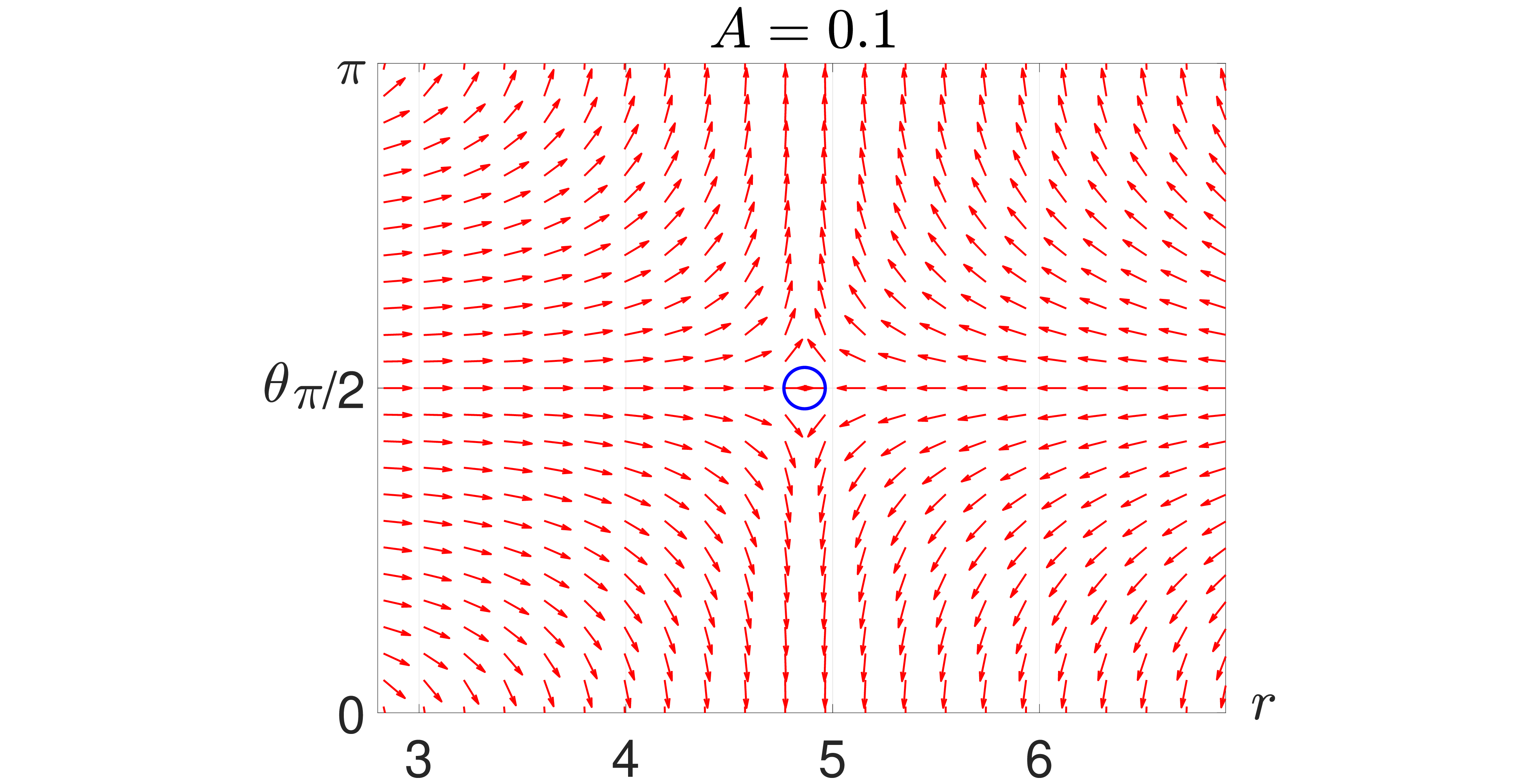}}
\hspace{-1.7cm}
\subfigure[]{\includegraphics[width=9.5cm,height=5cm]{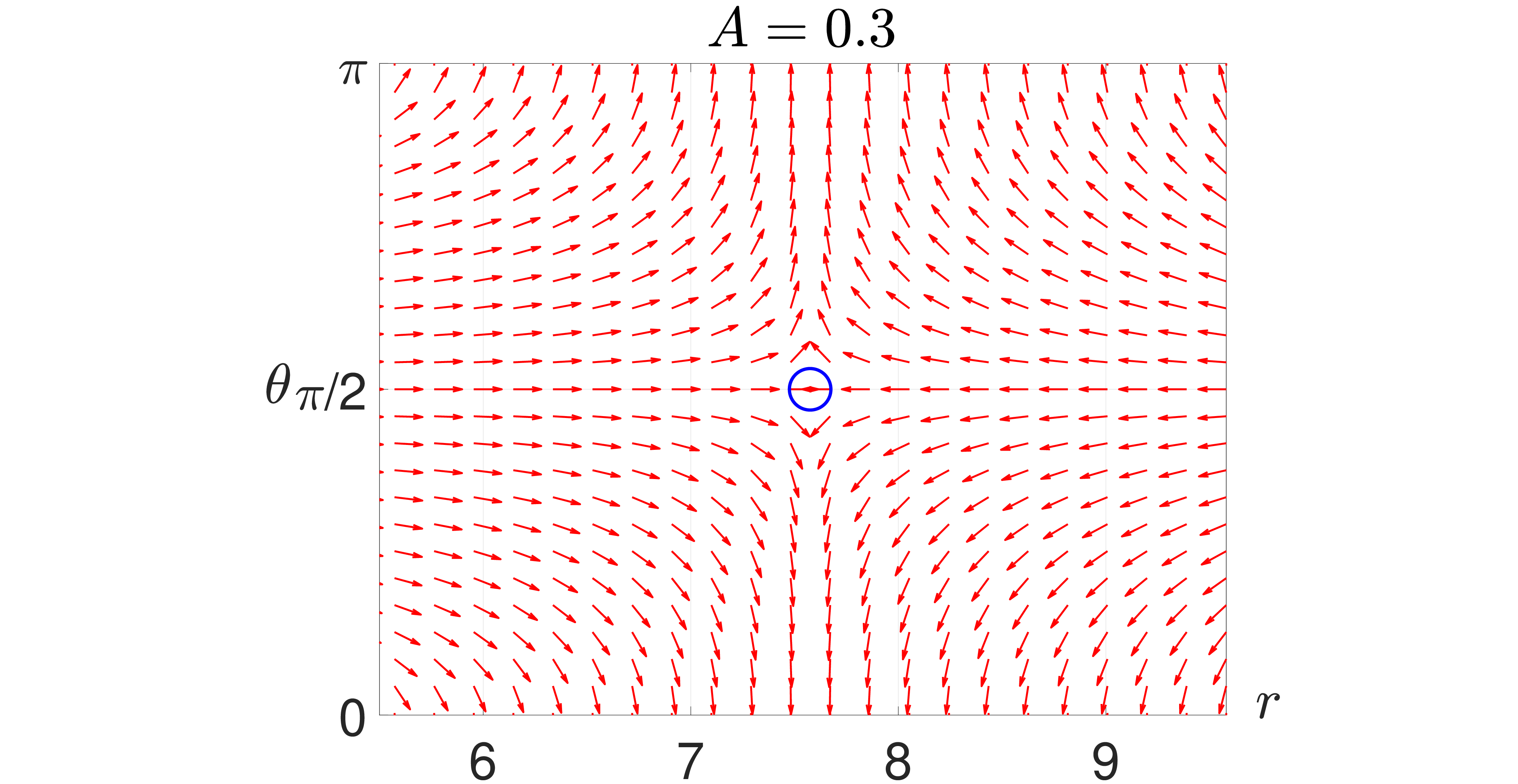}}
\\
\subfigure[]{\includegraphics[width=9.5cm,height=5cm]{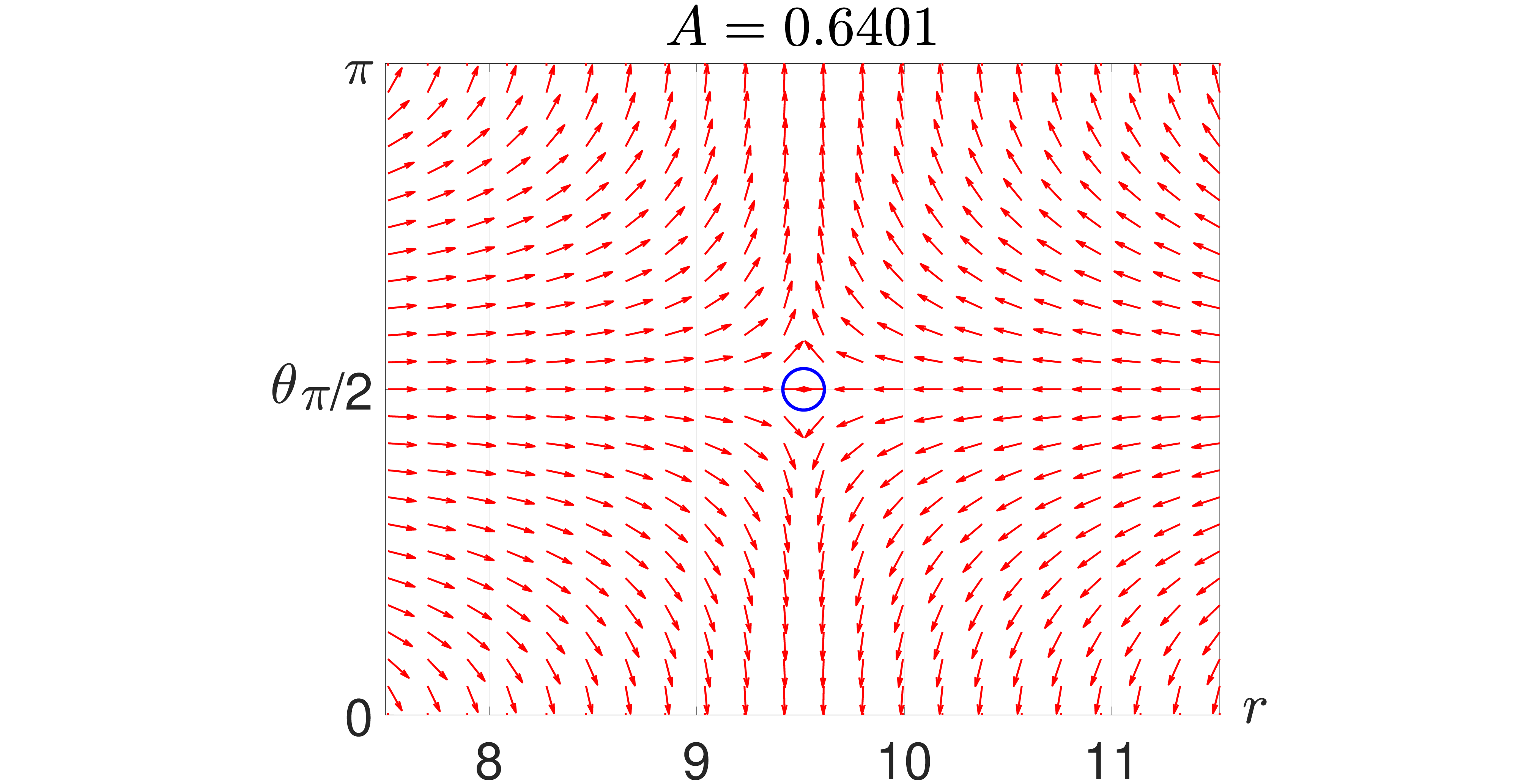}}
\hspace{-1.7cm}
\subfigure[]{\includegraphics[width=9.5cm,height=5cm]{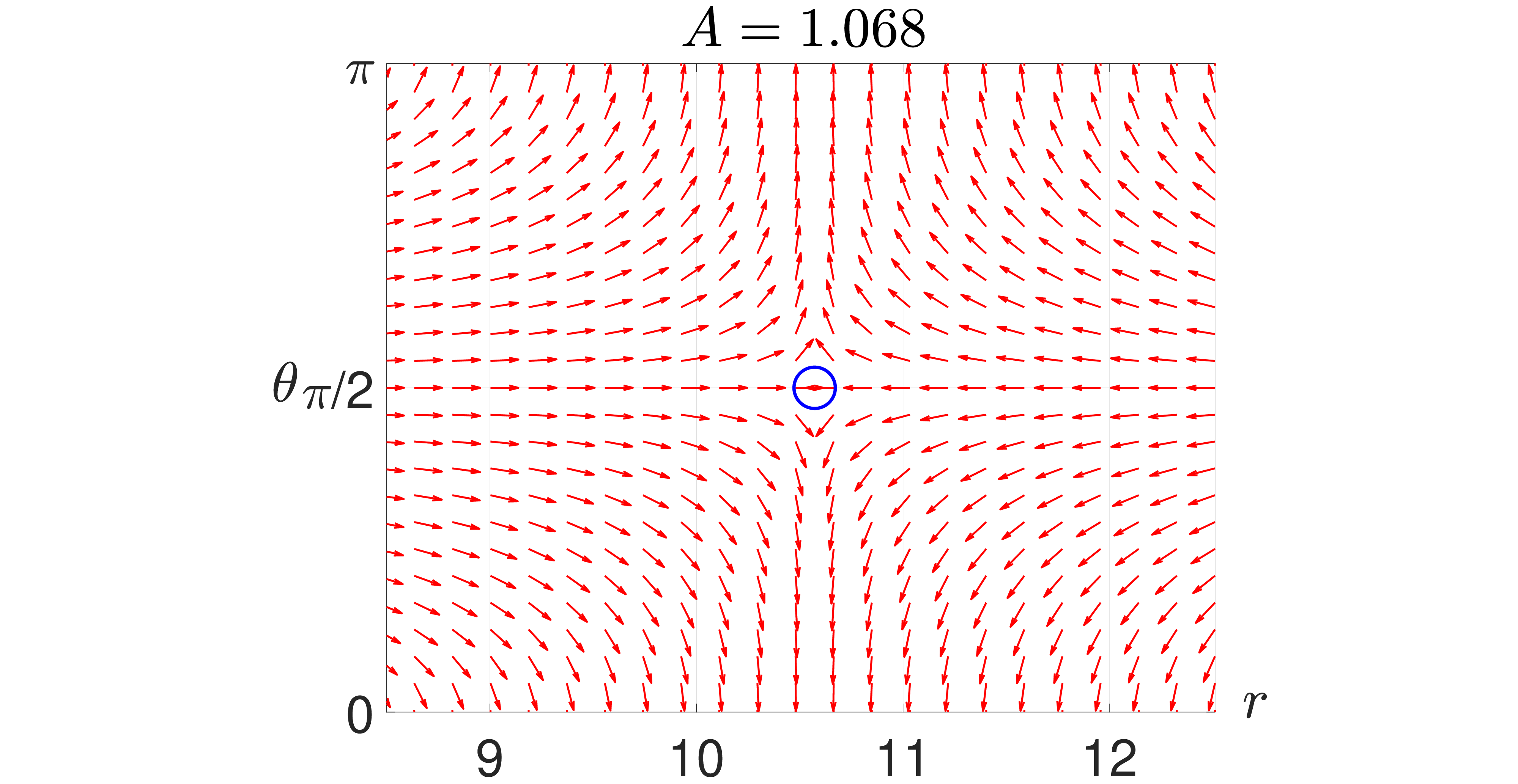}}
\vskip -1mm \caption{(Color online)The $r-\theta $ Vector field diagrams for different values of GUP correction parameter $A$ .}
\end{figure}

Then we analyze the behavior of the photon sphere for various values of the GUP correction parameter $A$. The results, illustrated in the Fig 4.3, show that the system maintains a total photon sphere topological charge of $W=-1$ for different $A$. The red arrows represent the unit vector field $n=\left( \frac{{{\phi }^{r}}}{\left\| \phi  \right\|}\frac{{{\phi }^{\theta }}}{\left\| \phi  \right\|} \right)$ on a portion of the $r-\theta $ plane. Clearly, when $A=0.1$, a critical point locates at $\text{(}r\text{,}\theta \text{)}=\text{(}4.864\text{,}\pi \text{/}2\text{)}$, for $A=0.3$, the critical point locates at $\text{(}r\text{,}\theta \text{)}=\text{(}7.575\text{,}\pi \text{/}2\text{)}$, for $A=0.6401$, it is at $\text{(}r\text{,}\theta \text{)}=\text{(}9.515\text{,}\pi \text{/}2\text{)}$, for $A=1.068$, it is at $\text{(}r\text{,}\theta \text{)}=\text{(}10.572\text{,}\pi \text{/}2\text{)}$. That is, the position of the critical point moves inward as $A$ increases.

The above results consistently demonstrate that, under GUP corrections, the total topological charge of the photon sphere for the deformed Schwarzschild black hole always remains $W=-1$. Although the critical point position shifts monotonically inward with increasing deformation parameter $A$, the overall topological structure of the vector field remains unchanged. The GUP neither breaks the conservation law of the photon sphere topological charge nor induces a topological phase transition of the photon sphere. Combined with the result that the winding number at the Davies phase transition point also remains $W=-1$, this paper reveals that within the current GUP correction framework, the topological properties of both the black hole thermodynamic phase space and the optical structure exhibit remarkable stability against quantum gravity corrections. Building on these insights, exploring the relationship between the topological charges of black holes \cite{73,74,75,76,77,78,79,80,81,82} and the topology of photon spheres presents a promising direction for future research. Such investigations could shed new light on gravitational lensing and black hole shadow formation, with far-reaching implications for astrophysical observations.

\section{Discussions and Conclusions}\label{five}

Based on the Schwarzschild metric corrected by the generalized uncertainty principle (GUP), this paper has systematically investigated the influence of quantum gravity effects on the topological charge of black hole thermodynamic phase transitions and the topological structure of photon spheres, and has derived constraint bounds for the GUP parameter by comparing with EHT observational data. The study reveals that, within the GUP-corrected framework, both the winding number at the Davies-type phase transition characterized by heat capacity divergence and the total topological charge of the photon sphere remain $W=-1$, exactly the same as in the standard Schwarzschild black hole case. Although the photon sphere radius and the shadow size decrease monotonically with increasing GUP correction parameter $A$, exhibiting an observable quantum-gravitational optical shift, the inward displacement of the critical point does not alter the overall topological structure of the vector field. These results indicate that the GUP correction neither destroys the conservation law of topological charges nor induces a topological phase transition at the thermodynamic or optical level, revealing the pronounced robustness of topological invariants against quantum gravity effects within the current correction framework. This further confirms that the universality of the Davies topological framework can be extended to black hole systems incorporating quantum gravity corrections. Most importantly, the intrinsic correlation between the topological charges of black holes and the topology of photon spheres opens up new theoretical perspectives for probing quantum gravity imprints in strong-field optical processes such as gravitational lensing and shadow formation. By comparing with the EHT observations of the Galactic center black hole Sgr A*, this paper establishes new observational constraint bounds for the GUP parameter, indicating that optical topological observations can serve as an effective means to constrain quantum gravity models, and the characteristic "correction is quantitative, topology is qualitative" feature provides important support for constructing a topological classification theory of black holes within the framework of quantum gravity.

\section*{Acknowledgments}
We would like to thank Prof. Ren Zhao for his indispensable discussions and comments. This work was supported by the Natural Science Foundation of Shanxi Province (202303021211180), Basic Research Program Project of Shanxi Province (202503021211241) and the Science Technology Plan Project of Datong City under Grant No. 2025072.

\end{document}